\documentclass[11pt,a4paper]{article}
\usepackage{jinstpub}
\usepackage{booktabs}
\usepackage{siunitx}
\usepackage{subcaption}
\usepackage{xcolor}
\usepackage{tikz}
\usetikzlibrary{arrows.meta,positioning,calc}

\title{Characterization of the NAPA-p2 Timing Pixel Prototype}

\author[1]{Christos Bakalis}
\author[3]{James E. Brau}
\author[4]{Szymon Bugiel}
\author[1]{Martin Breidenbach}
\author[1]{Xavier Defay}
\author[1]{Angelo Dragone}
\author[4]{Corentin Lemoine}
\author[1]{Lorenzo Rota}
\author[4]{Walter Snoeys}
\author[1,2]{Mirella Vassilev}
\author[1,2]{Caterina Vernieri}
\author[1]{Zhi Zheng}

\affiliation[1]{SLAC National Accelerator Laboratory, Menlo Park, CA, USA}
\affiliation[2]{Stanford University, Stanford, CA, USA}
\affiliation[3]{University of Oregon, Eugene, OR, USA}
\affiliation[4]{European Organization for Nuclear Research (CERN), Geneva, Switzerland}

\emailAdd{mvassil@stanford.edu}

\abstract{Future $e^+e^-$ colliders require low-mass tracking detectors
and highly granular electromagnetic calorimeters, motivating pixel sensors
with fine spatial resolution, low power consumption, and timing
capabilities. Monolithic active pixel sensors (MAPS) integrate the sensing volume and front-end electronics in the same CMOS process, enabling thin,
finely segmented detectors with a low material budget. Timing information on the
$\mathcal{O}(20~\mathrm{ns})$ scale can support bunch-crossing association,
while finer timing in MAPS remains a
forward-looking target. The NAPA (NAnosecond timing Pixel for large Area sensors) program studies compact timing pixel front-ends, targeting $\mathcal{O}(\mathrm{ns})$ timing with low-power operation compatible with large-area, air-cooled detectors. This paper presents laboratory measurements of the NAPA-p2 prototype using
calibrated internal charge injection and a pulsed 1080~nm laser.

At the nominal operating point of $700~\mathrm{nW}$ per pixel, corresponding to an active analog pixel power density of $112~\mathrm{mW/cm^2}$, the $24\times24$ pixel matrix with $25~\mu\mathrm{m}$ pitch has a mean
threshold of $112.5~e^-$ with a pixel-to-pixel RMS spread of $3.6~e^-$,
and a mean Equivalent Noise Charge (ENC) of $7.7~e^-$ with an RMS spread of
$1.2~e^-$.  Three front-end power configurations are studied, spanning an active analog power density of 32--224
$\mathrm{mW/cm^2}$. At an input charge of $550~e^-$, the
measured jitter improves from $560~\mathrm{ps}$ at the lowest power configuration to
$280~\mathrm{ps}$ at the highest, approaching the $240~\mathrm{ps}$ instrumental timing floor.
Together, these measurements quantify the NAPA-p2 power--timing trade-off and establish operating points for future design iterations and test-beam studies.}


\begin{document}
\maketitle
\flushbottom
\newpage

\section{Introduction}
Future $e^+e^-$ collider detectors require highly granular, low-mass silicon detectors with sufficiently low power consumption to permit lightweight cooling. For vertexing and tracking, fine spatial resolution and low material budget are essential for precision reconstruction of displaced vertices and low-momentum charged particles~\cite{FCCFeasibility:2025}. High-granularity electromagnetic calorimeters likewise benefit from fine transverse segmentation for shower imaging and particle-flow reconstruction.

Monolithic active pixel sensors (MAPS) integrate charge collection and front-end electronics in the same CMOS substrate, enabling thin sensors, small pixels, low input capacitance, and scalable large-area systems~\cite{Snoeys:2013maps,Kluge:2022its3}. MAPS are therefore attractive for tracking and vertexing and have also been proposed as active elements of highly granular sampling calorimeters~\cite{Apadula:2022maps}. Although detailed requirements differ between tracking and calorimetry, both applications motivate low-power, timing pixel technologies that can be deployed over large detector areas.

The FCC-ee collision environment, particularly at the $Z$ pole, motivates exploring timing in MAPS to manage detector occupancy and separate events. Collisions occur at 50~MHz, corresponding to a bunch spacing of 20~ns. Beam-induced backgrounds include incoherent-pair production and synchrotron radiation, with recent simulations predicting hit rates in the vertex detector up to $\mathcal{O}(200~\mathrm{MHz\,cm^{-2}})$~\cite{Boscolo:2025fccMDI}. Translating this hit rate into pixel occupancy depends on the pixel pitch, cluster size, integration time, and readout and buffering architecture. Current studies require an integration time below $1~\mu\mathrm{s}$ to limit the overlap of multiple $Z$ decays and  maintain a pixel occupancy below $10^{-3}$, while identifying a time resolution of $\mathcal{O}(20~\mathrm{ns})$ as sufficient for bunch-crossing association~\cite{Bacchetta:2022fccTracking,Ilg:2025fccTiming}. The benefit of finer timing remains to be quantified. 

For tracking applications, the material introduced by each layer must be minimized to reduce multiple scattering. Current FCC-ee vertex detector concepts target
a material budget of approximately $0.2$--$0.3\%\,X_0$ per layer. This
motivates the use of air cooling and imposes a corresponding power constraint of $20$--$50~\mathrm{mW/cm^2}$
~\cite{Bacchetta:2022fccTracking,Dam:2025fccDetectors}. Although integrating precise timing capabilities may improve tracking performance, it often comes at the expense of increased power consumption. Therefore, it is important to demonstrate a timing detector that can operate within these stringent power constraints, without compromising on other essential requirements.

The NAPA program investigates compact, low-power timing front-ends implemented in the 65~nm Tower Partners Semiconductor Co. (TPSCo) CMOS imaging process for tracking and electromagnetic calorimetry applications~\cite{Habib:2024napa}. NAPA was initially motivated in part by low-duty-cycle linear colliders, where power pulsing can substantially reduce the average power consumption. Extending the concept to continuously operating circular colliders, such as FCC-ee, requires careful consideration of the active power consumption and dead time associated with the front-end operation. 

NAPA treats nanosecond-scale timing as a forward-looking R\&D target. For a leading-edge front-end, the timing jitter depends on the electronic noise and signal slew rate. Increasing the front-end current can improve the slew rate, and hence the timing precision, at the cost of higher power consumption. NAPA aims to quantify this timing--power trade-off within the power constraints of lightweight FCC-ee tracking detectors, while informing possible applications in high granularity calorimetry.

\begin{figure}[htbp]
    \centering
    \includegraphics[width=0.25\textwidth]{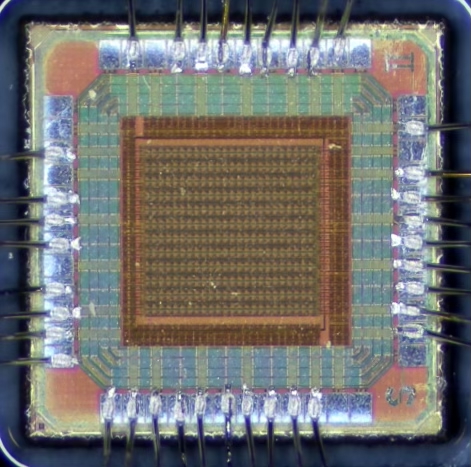}
    \caption{Wire-bonded NAPA-p2 chip.}
    \label{fig:napa_p2_chip}
\end{figure}

NAPA-p1 introduced the pixel architecture and translated future collider requirements into circuit-level noise, timing, and power targets~\cite{Habib:2024napa}. NAPA-p2 builds on that work and provides a platform for systematic laboratory characterization using internal charge injection and optical excitation. The prototype was fabricated as part of CERN's second engineering run (ER2) in 2026, has an overall size of 1.5$\times$1.5\,mm\textsuperscript{2}, and contains a $24\times24$ pixel matrix with $25~\mu\mathrm{m}$ pitch. The process was optimized by the foundry and CERN in the framework of the ALICE ITS3 upgrade~\cite{VicenteLeitao:2023moss}. Figure~\ref{fig:napa_p2_chip} shows the wire-bonded NAPA-p2 chip.

This paper describes the NAPA-p2 pixel front-end design and presents post-layout simulations and laboratory measurements using internal
charge injection and pulsed laser excitation.  We report the
threshold and noise across the pixel matrix and compare the measured
time walk and jitter for three front-end power configurations.

\section{Design and simulation of the pixel front-end circuitry}
\label{sec:design}
\begin{figure}[tbp]
    \centering
    \includegraphics[width=\textwidth]{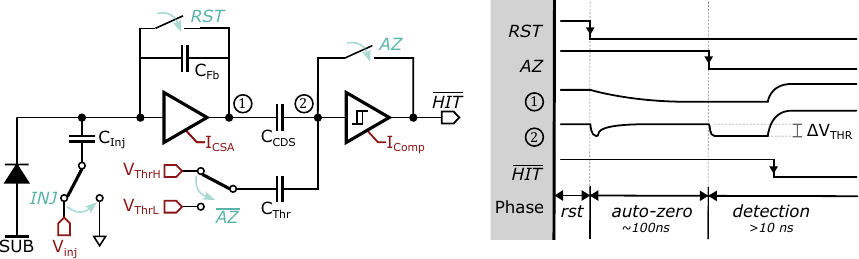}
    \caption{
    Simplified schematic (left) and timing diagram (right) of the pixel front-end circuitry. Digital control signals are shown in green italics, while analog reference signals are shown in red. The operation of the pixel is divided in three phases: reset (both CSA and discriminator are reset), auto-zero (where the discriminator offset is sampled) and detection (during which the front-end is able to detect the incoming signal).  
    }
    \label{fig:pixel}
\end{figure}

A simplified schematic architecture of the pixel is shown in Figure~\ref{fig:pixel}. The pixel consists of a sensing diode~\footnote{The sensor design has been kindly provided by the CERN Microelectronics and ALICE groups.}, a pulsed charge-injection circuit for calibration purposes, a single-stage charge-sensitive amplifier (CSA) with a switched reset scheme (controlled by \texttt{RST}), an auto-zeroed discriminator and simple digital logic.
The pixel adopts the same architecture as in the first prototype~\cite{Habib:2024napa}, with a few modifications: the buffer stage after the CSA has been eliminated to reduce power consumption, the threshold is applied through a differential programmable voltage (provided externally to the chip in this prototype), and the overall layout has been optimized to reduce the effect of parasitics and improve matching.

The CSA input transistor is a PMOS so that electron collection at the input node drives the device further into conduction, thus avoiding a current-limited leading-edge response at the CSA output. The discriminator is implemented as a single-stage amplifier with a periodically auto-zeroed input. This architecture, already adopted in pixels for hybrid detectors~\cite{gaioni,torino}, minimizes the pixel-to-pixel threshold dispersion. This is important in timing detectors based on a leading-edge discriminator because both jitter and time-walk for time of arrival (TOA) are affected by the ratio of the signal amplitude to the threshold~\cite{timepix}.

The discrimination threshold is applied capacitively as a voltage step on an AC-coupled node after the auto-zero switch opens (falling edge of \texttt{AZ}). The total capacitance at the floating comparator input (node~\textcircled{2}) is $C_{2} = C_{\mathrm{CDS}} + C_{\mathrm{Thr}} + C_{p2}$, where $C_{p2}$ represents the comparator gate capacitance and the layout parasitic.

Once the auto-zero switch opens, node~\textcircled{2} is in high impedance, and both the signal from the CSA output and threshold step $\Delta V_{Thr}$ see a capacitive divider with attenuation $\alpha$:
\begin{equation}
\alpha_{\mathrm{CDS}} = \frac{C_{\mathrm{CDS}}}{C_{2}},
\qquad
\alpha_{\mathrm{Thr}} = \frac{C_{\mathrm{Thr}}}{C_{2}}.
\end{equation}
Since $C_{2}$ appears in both attenuation factors, it cancels, and the pixel threshold, expressed as input charge, becomes:
\begin{equation}
Q_{\mathrm{thr}} = C_{\mathrm{Fb}}\,
\frac{C_{\mathrm{Thr}}}{C_{\mathrm{CDS}}}\,
\Delta V_{\mathrm{Thr}}.
\end{equation}
The threshold is therefore set by the ratio of capacitances and a voltage difference, and it is independent of the capacitance at node~\textcircled{2}. Because capacitances offer the best matching performance of all circuit primitives in modern CMOS nodes, and since variations due to process variations will cancel out, the threshold dispersion over large areas can be minimized.

Without auto-zeroing, the discriminator input-pair dimensions would set both the offset (as the inverse square root of area) and the load capacitance seen by the CSA (proportional to area), resulting in opposing optimization for threshold dispersion and timing. Auto-zeroing breaks this limitation without the large area penalty introduced by trimming circuitry: the input pair size can be minimized, thus maximizing circuit bandwidth and the rise-time of the signal at node~\textcircled{2}. 

It is worth noting three things about the timing and noise performance. First, the ENC is independent of bias current: in a shaper-less CSA architecture, the input transistor's transconductance scales both the input-referred thermal noise voltage and the noise bandwidth in the same proportion, thus resulting in the same ENC for different values of \texttt{I\textsubscript{CSA}}. In other words, the achievable timing-per-power figure is set only by the capacitive network and by the threshold-to-signal ratio. Second, the auto-zero circuits also act as a Correlated Double Sampling (CDS) noise shaper, which removes low-frequency noise such as flicker noise from the CSA devices. This allows the usage of small area devices, thus reducing the capacitive load at the CSA output \textcircled{1} and maximizing the bandwidth. Finally, the bandwidth of the circuit depends on the phase of operation. During the auto-zero phase, the capacitance $C_{\mathrm{CDS}}$ is connected to a low-impedance node and loads the node \textcircled{1}, reducing the noise bandwidth sampled across the capacitor. During the detection phase $C_{\mathrm{CDS}}$ is instead connected in series with the floating node \textcircled{2}, thus maximizing the bandwidth of the circuit.  

Auto-zeroing is required periodically, at an interval dictated by leakage-induced drift at the comparator input. Reset and auto-zero operation, whose duration combined is approximately \SI{150}{ns}, can be done either before a bunch train (e.g. $e^+e^-$ linear colliders such as ILC or C$^3$~\cite{ILCTDRAccelerator,Bai:2021c3}) or between bunches (e.g. FCC or Muon collider~\cite{FCC:2018evy,Black:2022cth}). Because of the time-variant nature of the front-end, it is possible to operate in-pixel timing cuts by adjusting the timing of the \texttt{RST} and \texttt{AZ} signals, enabling rejection of unwanted background signals early in the readout chain.

NAPA-p2 reduces power by removing the post-CSA buffer. Layout optimization limits the capacitive load seen directly by the CSA output, while discriminator auto-zeroing controls threshold dispersion. The resulting architecture remains constrained by the stability of the external threshold references, dead time from periodic auto-zeroing, and the power--timing dependence of the front end.

\begin{table}[h!]
  \centering
  \caption{Front-end design parameters (nominal) and simulation results (post-layout).}
  \label{tab:design}
  \begin{tabular}{@{}lr@{\qquad}!{\vrule}@{\qquad}lr@{}}
    \toprule
    Design Parameter & Value & Simulation Result & Value \\ 
    \midrule
    $C_\mathrm{Fb}$         & \SI{0.36}{fF}  & Power/pixel       & \SI{700}{nW}      \\
    $C_\mathrm{Inj}$        & \SI{0.36}{fF}  & ENC               & \SI{7}{e^-}       \\
    $C_\mathrm{CDS}$        & \SI{9.60}{fF}  & Threshold  & \SI{68}{e^-}     \\
    $C_\mathrm{Thr}$        & \SI{0.96}{fF}  & Time walk for $Q_\mathrm{in}>\SI{150}{e^-}$ & \SI{41}{ns}    \\
    $I_\mathrm{CSA}$        & \SI{520}{nA}   & Jitter$^{a}$ at $Q_\mathrm{in}=\SI{550}{e^-}$     & \SI{220}{ps}   \\
    $I_\mathrm{Comp}$       & \SI{100}{nA}   & & \\
    \bottomrule
  \end{tabular}
  \begin{minipage}{0.82\linewidth}
  \footnotesize $^{a}$ The simulated jitter excludes contributions from the sensor and digital readout.
  \end{minipage}
\end{table}

The nominal values of the components and bias currents in the pixel are reported in Table~\ref{tab:design}. A detailed and analytical discussion of the circuit design, together with a comparison of performance with other implementations, goes beyond the scope of this paper and will be provided in future publications.


\subsection{Simulated discriminator threshold-to-charge conversion}
\label{sec:design_simulation}
The discriminator threshold is controlled by the differential threshold voltage, $\Delta V_{\mathrm{Thr}}=V_{\mathrm{Thr,H}}-V_{\mathrm{Thr,L}}$, with both reference voltages set independently by external DACs. Post-layout simulation gives an approximately linear conversion between $\Delta V_{\mathrm{Thr}}$ and equivalent input charge,
\begin{equation}
Q_{\mathrm{thr}} \simeq 325\,\Delta V_{\mathrm{Thr}} + 48,
\end{equation}
where $Q_{\mathrm{thr}}$ is in electrons and $\Delta V_{\mathrm{Thr}}$ is in volts. Unless otherwise stated, quoted threshold values in these studies use this threshold-derived charge scale. The absolute electron scale associated with this conversion is cross-checked in Appendix~\ref{app:absolute_optical_calibration} using the photon-statistics method applied to optical S-curves.

\subsection{Power configurations and simulated timing response}
\label{sec:simulated_timing_response}

To study the power--timing trade-off, three front-end current
configurations are used throughout this work: a low power point, the
nominal operating point, and a high power point. These configurations are
used both in post-layout simulations and in laboratory measurements.
The front-end current is configured through external reference currents
supplied to the chip, which are divided and distributed on chip before
reaching the individual pixels. Table~\ref{tab:power_configs} reports the
corresponding estimated per-pixel currents and analog power consumption.

The three front-end configurations span an estimated analog power
consumption of $0.2$--$1.4~\mu\mathrm{W}$ per pixel, corresponding to
$32$--$224~\mathrm{mW/cm^2}$ for a $25~\mu\mathrm{m}$ pixel pitch. The
nominal configuration operates at approximately $0.7~\mu\mathrm{W}$ per
pixel, or $112~\mathrm{mW/cm^2}$. Since the analog power scales approximately linearly with the
front-end bias currents, these operating points probe the dependence of
timing performance on power density.

\begin{table}[htbp]
    \centering
    \caption{Front-end operating configurations used in simulation and
    measurement. Power densities are estimated for a $25~\mu\mathrm{m}$
    pixel pitch.}
    \label{tab:power_configs}
    \begin{tabular}{lcccc}
        \toprule
        Configuration & Power/pixel & Power density &
        $I_{\mathrm{CSA}}$ &
        $I_{\mathrm{Comp}}$ \\
        \midrule
        Low power  & $200~\mathrm{nW}$       & $32~\mathrm{mW/cm^2}$  & $130~\mathrm{nA}$      & $50~\mathrm{nA}$ \\
        Nominal    & $700~\mathrm{nW}$       & $112~\mathrm{mW/cm^2}$ & $520~\mathrm{nA}$      & $100~\mathrm{nA}$ \\
        High power & $1.4~\mu\mathrm{W}$     & $224~\mathrm{mW/cm^2}$ & $1.04~\mu\mathrm{A}$   & $300~\mathrm{nA}$ \\
        \bottomrule
    \end{tabular}
\end{table}

\begin{figure}[htbp]
    \centering
    \includegraphics[width=0.6\textwidth]{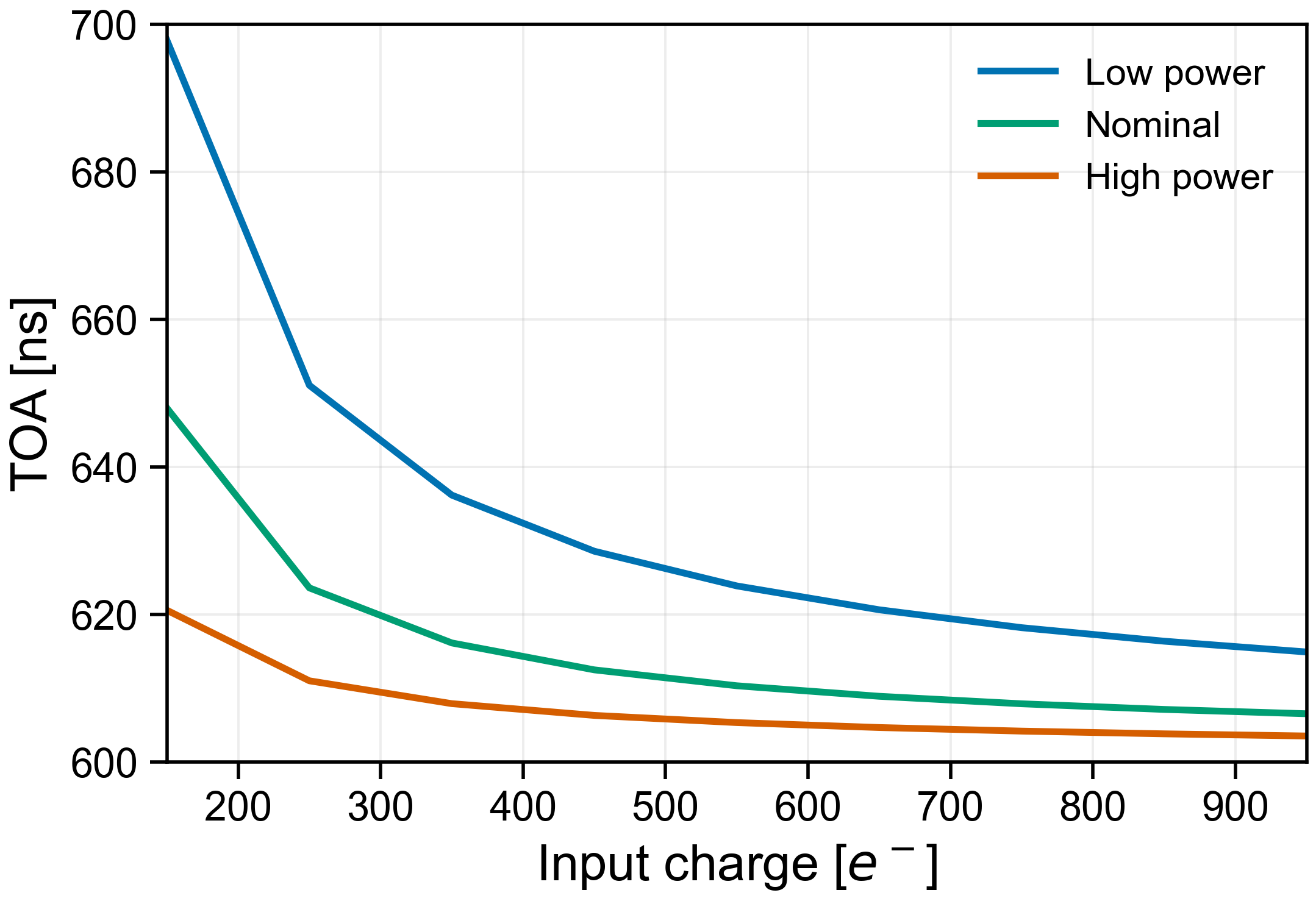}
    \caption{
    Simulated leading-edge time of arrival as a function of input charge
    for the three front-end power configurations. The
    time walk between $300$ and $700~e^-$ is $24.2$, $11.5$, and
    $5.0~\mathrm{ns}$ for the low-power, nominal, and high-power
    configurations, respectively.
    }
    \label{fig:toa_sim}
\end{figure}

Post-layout transient simulations are performed for the three operating
configurations in Table~\ref{tab:power_configs}. Figure~\ref{fig:toa_sim}
shows the simulated leading-edge time of arrival as a function of input
charge for a common threshold setting, corresponding to an input threshold
of approximately $68~e^-$.

Increasing the input charge reduces the leading-edge
time of arrival, while increasing the front-end current gives an earlier
and flatter response. The simulated time walk between $300$ and $700~e^-$ is
$24.2$, $11.5$, and $5.0~\mathrm{ns}$ for the low-power, nominal, and
high-power configurations, respectively. For the nominal
configuration, the post-layout simulation gives a jitter of approximately
$220~\mathrm{ps}$ for an input charge of $550~e^-$.

\section{Experimental setup}

The NAPA-p2 chip is operated on a custom carrier board that provides the electrical interface between the sensor prototype, external bias supplies, and the FPGA-based control and readout system. The
digital board is powered by a Korad KD3005D supply set to $6~\mathrm{V}$. The carrier board distributes the analog reference voltages used by the discriminator, the bias currents for the CSA and comparator, the substrate bias, and the digital configuration and readout signals. The FPGA configures the pixel matrix, controls the internal charge-injection sequence, defines the acquisition window, and records the digital discriminator outputs. For these
measurements, a row and column selector routes the digital \texttt{HIT}
signal from one pixel to the FPGA. Measurements are performed at room temperature with fan cooling.

Since the matrix readout is binary, measurements of threshold, noise, fake-hit rate, and laser-response are based on hit probability rather than analog pulse height. Timing measurements are performed using the delay between an external reference signal and the digital output of a selected pixel, as described in Section~\ref{sec:timing_observables}.

\subsection{Operating configurations}
\label{sec:operating_configurations}

Unless otherwise stated, the chip is operated at the nominal front-end power
configuration, as shown in Table~\ref{tab:power_configs}. Measurements are
performed at substrate biases of $V_{\mathrm{sub}}=-0.6~\mathrm{V}$
and $-1.2~\mathrm{V}$. The $-0.6~\mathrm{V}$ setting provides a 
low reverse bias operating point, while $-1.2~\mathrm{V}$ is the largest
reverse substrate bias reliably modeled in simulations. Increasing the
magnitude of $V_{\mathrm{sub}}$ is expected to increase the
depleted volume and electric field near the collection electrode, with a
corresponding increase in leakage current. The current drawn from the
substrate-bias supply is $0.007~\mu\mathrm{A}$ and $0.054~\mu\mathrm{A}$ at
$V_{\mathrm{sub}}=-0.6~\mathrm{V}$ and
$V_{\mathrm{sub}}=-1.2~\mathrm{V}$ respectively.

The nominal threshold setting used for most measurements is
$V_{\mathrm{Thr,L}}=0.4~\mathrm{V}$ and
$V_{\mathrm{Thr,H}}=0.6~\mathrm{V}$, corresponding to
$\Delta V_{\mathrm{Thr}}=200~\mathrm{mV}$, or
$113~e^-$ on the simulated threshold-derived charge scale discussed in
Section~\ref{sec:design_simulation}. Additional scans vary
$V_{\mathrm{Thr,H}}$ between $0.45$ and $1.2~\mathrm{V}$ while keeping
$V_{\mathrm{Thr,L}}$ fixed, corresponding to a threshold  range of
$64.25$--$308~e^-$.

The internal charge-injection circuit provides the electrical charge reference for threshold, noise, and timing measurements. The injected charge is set by a $0.36~\mathrm{fF}$ injection capacitor driven by the FastDAC voltage,
\[
Q_{\mathrm{inj}} =
C_{\mathrm{inj}} V_{\mathrm{FastDAC}} .
\]
Using the nominal value of $C_{\mathrm{inj}}$, this gives
\[
1~\mathrm{mV} \simeq 2.3~e^- .
\]

\subsection{Laser setup}
\label{sec:laser_setup}

A pulsed 1080~nm laser is used to generate charge in the silicon sensor volume, providing a complementary external stimulus to the internal electrical injection. The photon energy at this wavelength is
\[
E_{\gamma}
=
\frac{hc}{\lambda}
\simeq
1.15~\mathrm{eV}.
\]

This energy is slightly above the silicon band gap at room temperature, so each absorbed photon can generate one electron--hole pair. A fraction of the generated electrons is collected by the pixel sensing diode and processed by the CSA and discriminator; the resulting charge is determined experimentally using the pixel-by-pixel optical calibration described in Section~\ref{sec:laser_charge_calibration}.

The laser setup uses a PicoQuant LDH-P-C-1080 picosecond pulsed diode laser head driven by a Sepia PDL 810 laser driver~\cite{PicoQuantLDHSeries,PicoQuantSepiaPDL810}. The laser head has vendor-specified pulse widths below 50 ps and operation up to 80 MHz. The Sepia laser driver can run in an internally or an externally triggered pulsed mode. In external trigger mode, which is used for these studies, the specified delay from trigger input to optical output is approximately 35 ns and the typical driver jitter is 3-5 ps.

The optical chain consists of the laser head, followed by fiber coupling, polarization-maintaining single-mode fiber, collimation, and micro-focus optics. The free-space beam from the laser head is elliptical before fiber coupling, with typical dimensions of order $1.5 \times 3.5~\mathrm{mm}^2$. The focusing optics are intended to produce a spot size of approximately $6~\mu\mathrm{m}$ at the focal plane.

The sensor position is controlled with a motorized Zaber stage, consisting of three X-LSM100A linear stages. Each axis provides a travel range of 101.6~mm, with sub-micron commanded step size and micron-scale repeatability.

The laser is operated in the externally triggered pulsed mode and the optical pulse is aligned with the pixel detection
window. The DAQ defines the NAPA acquisition sequence and generates a laser trigger with a programmable offset. The trigger is passed to a PicoScope 6424E~\cite{PicoScope6424E}, which shapes the signal into the negative trigger pulse required by the Sepia PDL 810 laser driver and provides the external timing reference for the pixel-output measurement. The temporal alignment is verified by scanning the trigger offset and
identifying the plateau in the measured pixel hit probability.

\begin{figure}[t]
    \centering
    \includegraphics[width=0.75\textwidth]
    {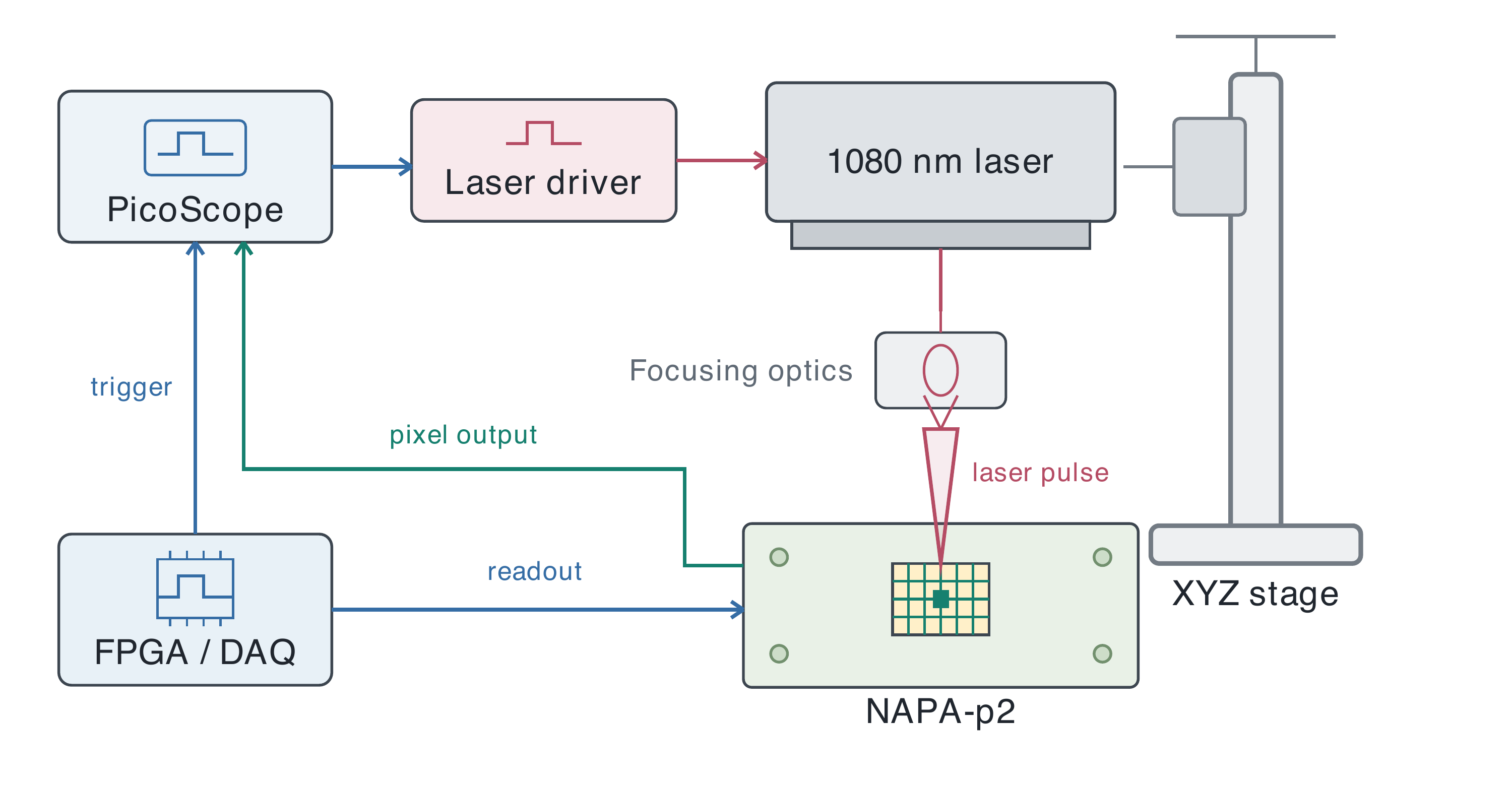}
    \caption{
    Schematic of the pulsed-laser measurement setup. The DAQ controls the
    readout sequence and laser trigger. The 1080~nm laser pulse
    illuminates pixels in the NAPA-p2 matrix, whose output is recorded with the
    PicoScope. The optical assembly is positioned using an XYZ stage.
    }
    \label{fig:laser_timing_setup}
\end{figure}

The laser illuminates the $24\times24$ pixel matrix from the backside.
The stage is scanned in $x$ and $y$ to bring the beam within the active
matrix, and along the optical axis to adjust the focus using the measured
hit probability. The stage is then held at a single position for the
calibration and timing scans, without repositioning or refocusing the
beam for individual pixels. At this fixed position, away from the focal plane, laser-induced hits
are observed across much of the matrix. The setup is shown schematically
in Figure~\ref{fig:laser_timing_setup}.

\section{Electrical characterization}
\label{sec:elec_char}
The electrical characterization establishes the baseline front-end response. Internal charge injection is used to measure the threshold and ENC, while fake-hit measurements quantify the noise occupancy of the matrix in the absence of an external stimulus.

\subsection{Fake-hit rate}
\label{sec:fake_hit_rate}

The fake-hit rate (FHR) characterizes the intrinsic noise occupancy of the pixel matrix. For each
pixel,
\[
\mathrm{FHR}_{i,j}
=
\frac{N_{\mathrm{fake},i,j}}{N_{\mathrm{trig}}}.
\]
where $N_{\mathrm{fake},i,j}$ is the number of triggers in which the
pixel records a hit without an applied stimulus, and $N_{\mathrm{trig}}$
is the total number of triggers.

At each threshold and substrate bias setting, 5000 readout opportunities
are recorded per pixel. The programmed sensitive window is $1.152~\mu\mathrm{s}$ per
readout. Pixels with no
observed hits are classified as quiet. The single-pixel one-hit sensitivity is
$2.0\times10^{-4}$ hits per trigger. All 576 pixels respond to internal
charge injection. 

\begin{figure}[htbp]
    \centering
    \includegraphics[width=0.6\linewidth]{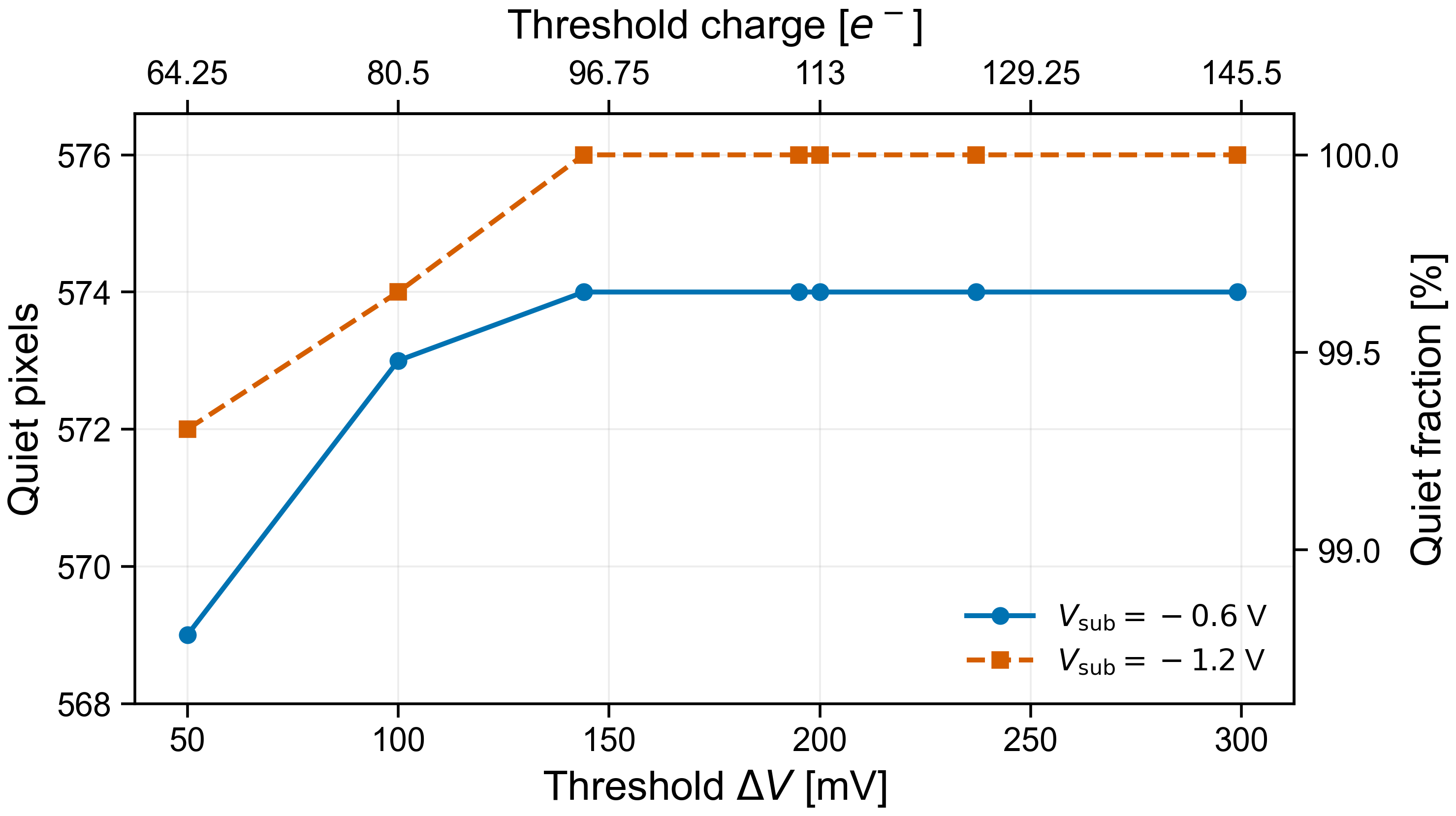}
    \caption{
        Fraction of pixels with no observed fake hits as a function of
        discriminator threshold for substrate biases of $-0.6~\mathrm{V}$
        and $-1.2~\mathrm{V}$. For each operating point, 5000 readout
        opportunities are collected per pixel, corresponding to a
        single-count sensitivity of $2\times10^{-4}$ per readout
        opportunity. The matrix contains 576 pixels. 
    }
    \label{fig:quiet_pixels}
\end{figure}

Figure~\ref{fig:quiet_pixels} shows the quiet-pixel fraction as a function
of the discriminator threshold for substrate biases of $-0.6$ and
$-1.2~\mathrm{V}$. More than 98\% of the
576 pixels are quiet even at the lowest threshold of $64.25~e^-$.  The quiet fraction increases with
threshold and approaches 100\% at higher threshold settings.

At the nominal threshold, $\Delta V_{\mathrm{Thr}}=200~\mathrm{mV}$, and
$V_{\mathrm{sub}}=-0.6~\mathrm{V}$, two pixels account for all
120 fake hits, giving a full-matrix average of $4.17\times10^{-5}$
hits per pixel per trigger. No hits are observed in the other
574 pixels at $-0.6~\mathrm{V}$ or in the full matrix at
$-1.2~\mathrm{V}$. In the absence of observed hits, the 95\% 
upper limit on the average FHR is $1.04\times10^{-6}$ hits per pixel
per trigger.

\subsection{Threshold and ENC}
\begin{figure}[htbp]
    \centering
    \includegraphics[width=0.55\textwidth]
    {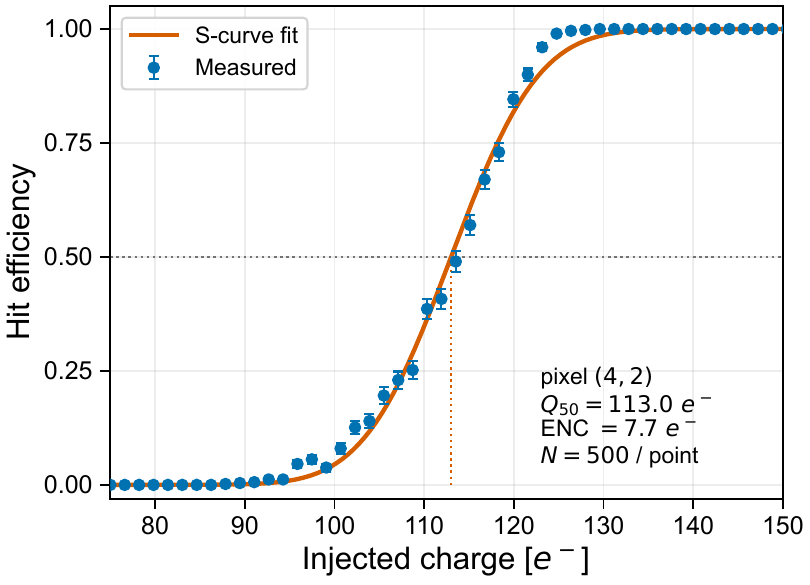}
    \caption{
    Representative internal injection S-curve for one pixel. The fitted
    response gives a threshold of $113.0~e^-$ and an ENC of $7.7~e^-$.
    }
    \label{fig:representative_injection_scurve}
\end{figure}

Threshold and ENC are measured using internal charge injection. For each pixel, the injected charge is scanned and the hit probability is measured. The resulting S-curve is fit with
\[
P_{\mathrm{hit}}(Q) =
\frac{1}{2}
\mathrm{erfc}
\left(
\frac{Q_{\mathrm{thr}} - Q}{\sqrt{2}\sigma_Q}
\right),
\]
where $Q_{\mathrm{thr}}$ is the extracted threshold and $\sigma_Q$ is the ENC.
A representative
internal injection S-curve for one pixel is shown in
Figure~\ref{fig:representative_injection_scurve}. The fitted midpoint gives
$Q_{\mathrm{thr}}$, while the fitted width gives $\sigma_Q$.

Reported charge values use the threshold-derived charge scale defined in
Section~\ref{sec:design_simulation}. The relation between this scale and the
nominal internal injection scale from
$C_{\mathrm{inj}}V_{\mathrm{FastDAC}}/e$ is discussed in
Section~\ref{sec:charge_conv}.

\begin{figure}[htbp]
    \centering

    \begin{subfigure}{0.85\textwidth}
        \centering
        \includegraphics[width=\textwidth]{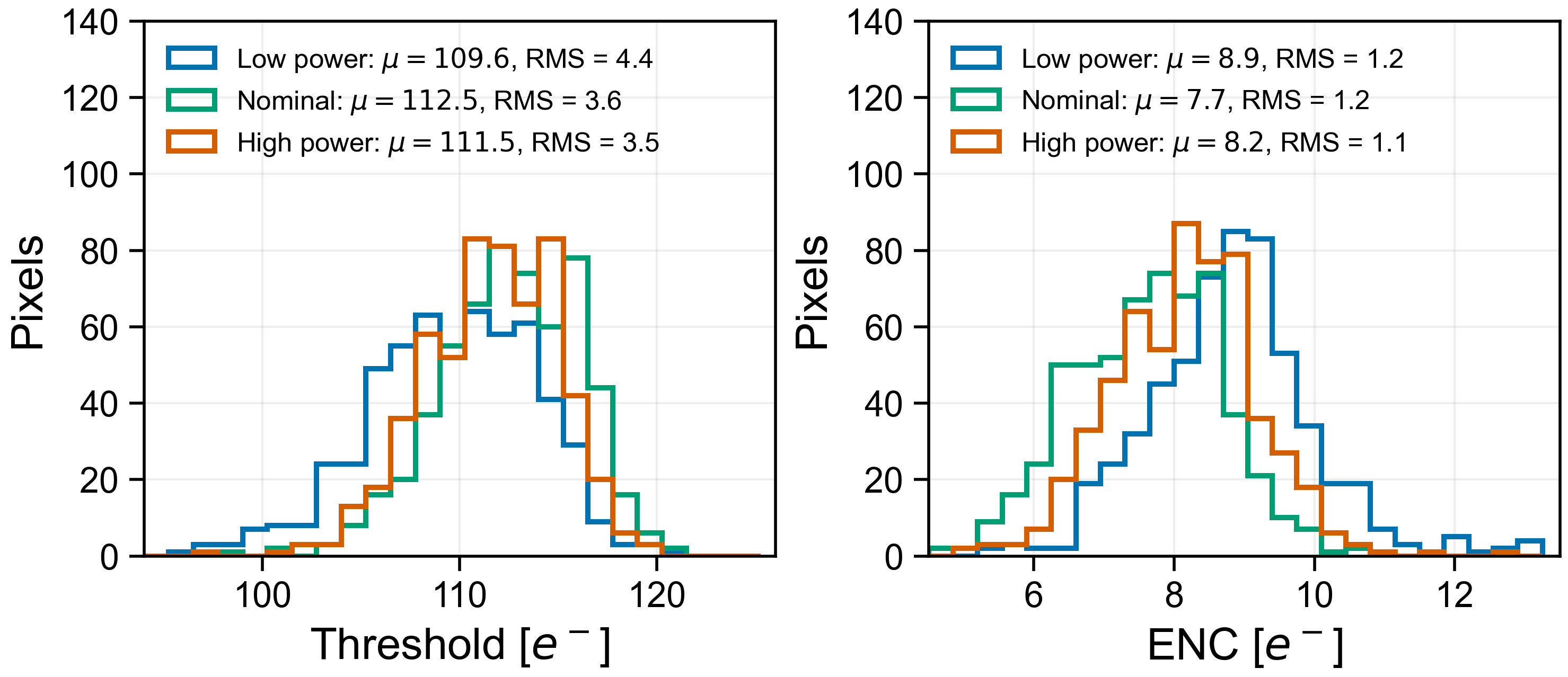}
        \caption{$V_{\mathrm{sub}}=-0.6~\mathrm{V}$.}
        \label{fig:thr_enc_dist_m0p6}
    \end{subfigure}
    \vspace{0.5em}
    \begin{subfigure}{0.85\textwidth}
        \centering
        \includegraphics[width=\textwidth]{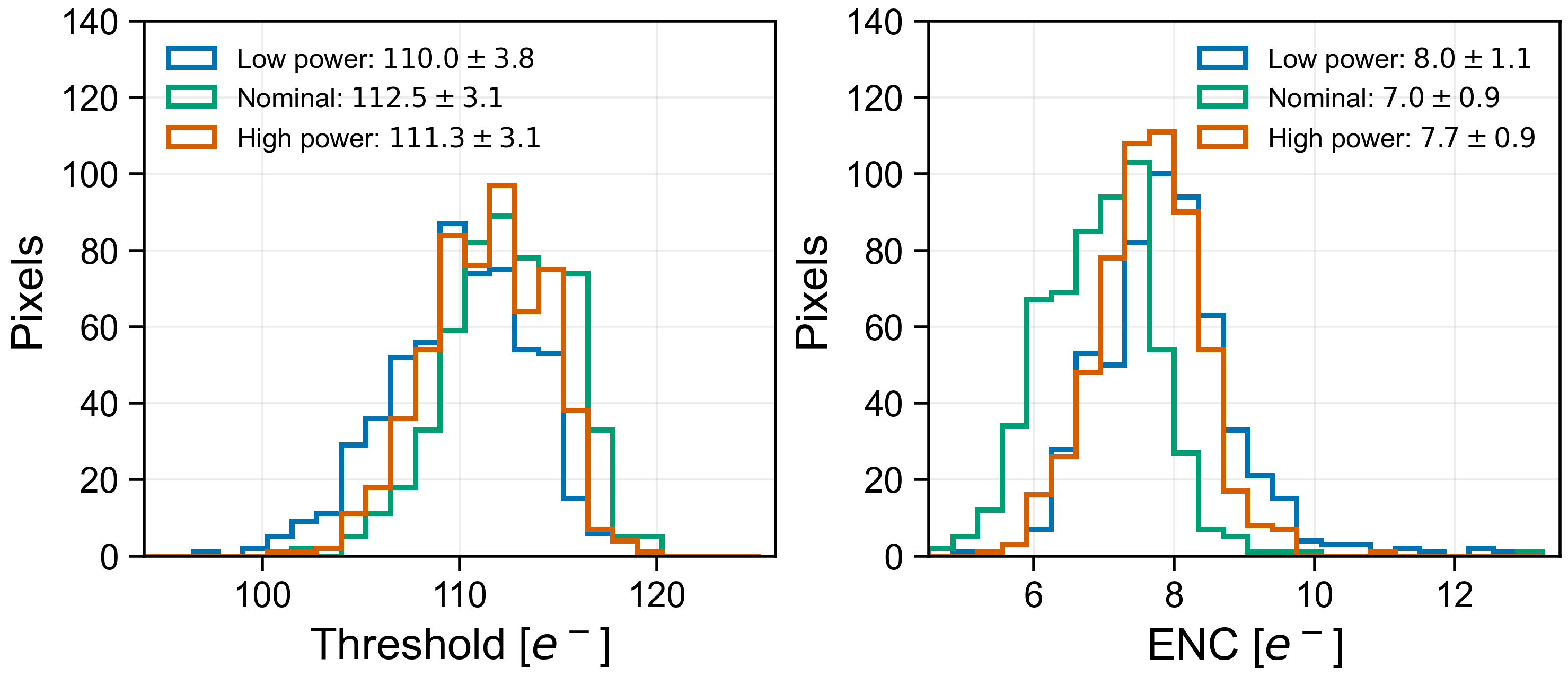}
        \caption{$V_{\mathrm{sub}}=-1.2~\mathrm{V}$.}
        \label{fig:thr_enc_dist_m1p2}
    \end{subfigure}

    \caption{Full-matrix threshold (left) and ENC (right) distributions
    for the low-power, nominal, and high-power front-end configurations
    at $\Delta V_{\mathrm{Thr}}=200~\mathrm{mV}$ for substrate biases of
    (a) $-0.6~\mathrm{V}$ and (b) $-1.2~\mathrm{V}$.}
    \label{fig:thr_enc_dist}
\end{figure}

\begin{figure}[htbp]
    \centering
    \includegraphics[width=0.75\textwidth]{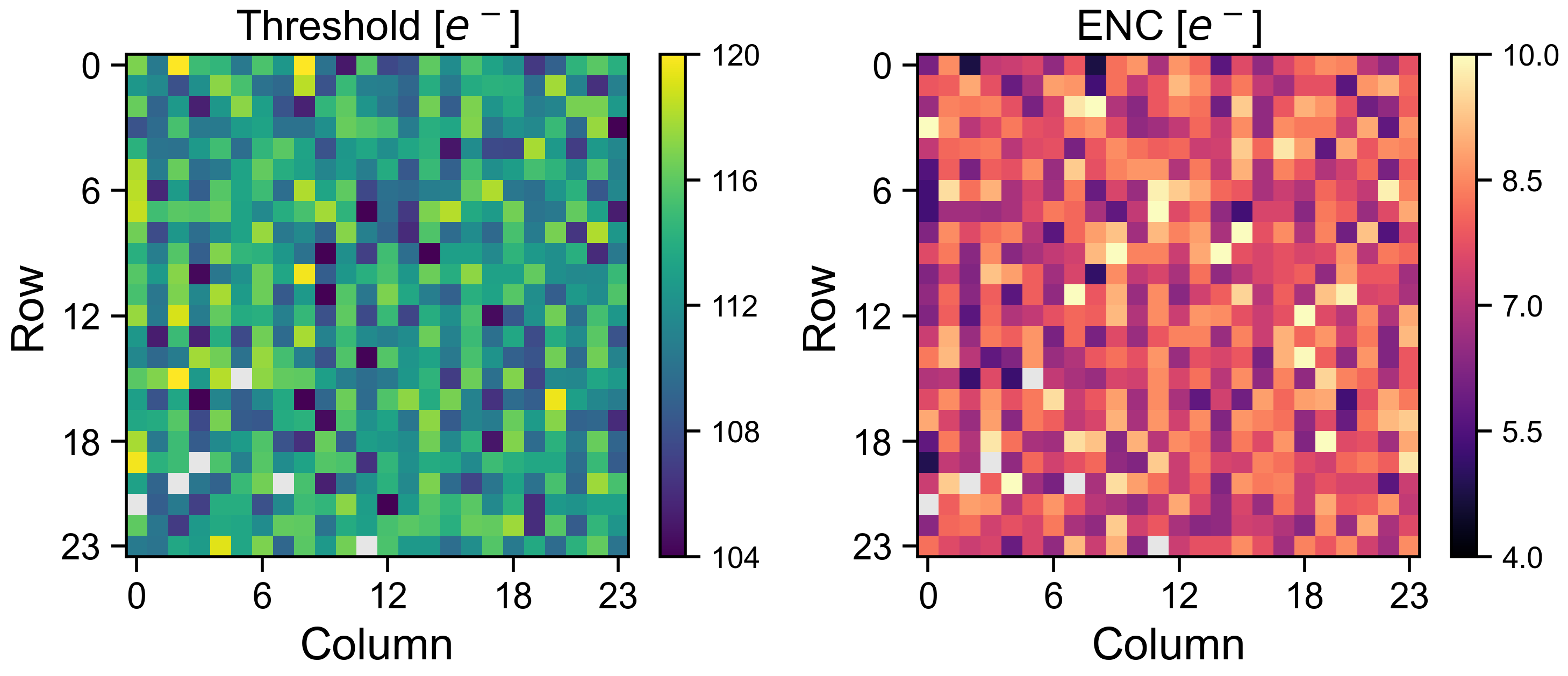}
    \caption{
    Full-matrix threshold and ENC maps for the nominal front-end
    configuration at $\Delta V_{\mathrm{Thr}}=200~\mathrm{mV}$ and
    $V_{\mathrm{sub}}=-0.6~\mathrm{V}$.
    }
    \label{fig:thr_enc_maps}
\end{figure}

The measurement is repeated for several discriminator threshold settings,
substrate biases, and front-end power configurations. 
Figure~\ref{fig:thr_enc_dist} shows full-matrix threshold
and ENC distributions at $\Delta V_{\mathrm{Thr}}=200~\mathrm{mV}$ and
$V_{\mathrm{sub}}=-0.6, -1.2~\mathrm{V}$ for the three power configurations. Figure~\ref{fig:thr_enc_maps} shows the corresponding
threshold and ENC maps at $V_{\mathrm{sub}}=-0.6~\mathrm{V}$ for one chip.

The threshold response is uniform across the matrix. For a direct comparison, the same set of 570 pixels with valid threshold
and ENC fits is used in all three power configurations for $V_{\mathrm{sub}}=-0.6~\mathrm{V}$ and $V_{\mathrm{sub}}=-1.2~\mathrm{V}$. After applying the
threshold-derived charge scale described in Section~\ref{sec:charge_conv},
the three power configurations give mean thresholds ranging $110$--$113~e^-$, with
pixel-to-pixel RMS spreads of $3.1$--$4.4~e^-$. In the nominal
configuration, the measured threshold and ENC are
$112.5\pm3.6~e^-$ and $7.7\pm1.2~e^-$ at
$V_{\mathrm{sub}}=-0.6~\mathrm{V}$, and
$112.5\pm3.1~e^-$ and $7.0\pm0.9~e^-$ at
$V_{\mathrm{sub}}=-1.2~\mathrm{V}$. The measured ENC is
consistent with the post-layout simulation expectation of $7~e^-$. The
measured threshold is also consistent with the nominal simulated value of
$113~e^-$ for $\Delta V_{\mathrm{Thr}}=200~\mathrm{mV}$.

The few electron RMS threshold dispersion is consistent with the offset compensation
provided by the auto-zero comparator architecture and corresponds to $3.2\%$
of the mean threshold at
$V_{\mathrm{sub}}=-0.6~\mathrm{V}$ and $2.8\%$ at
$V_{\mathrm{sub}}=-1.2~\mathrm{V}$. For comparison, the DPTS
prototype implemented in the same 65~nm CMOS imaging technology at $V_{\mathrm{sub}}=-1.2~\mathrm{V}$ showed an
RMS threshold dispersion of $13~e^-$ at a threshold of $183~e^-$, or $7.1\%$ of its mean threshold
~\cite{Aglieri_Rinella_2023}.

\subsection{Internal charge injection calibration}
\label{sec:charge_conv}
Internal injection S-curves are used to compare the nominally used threshold-derived charge scale,
defined in Section~\ref{sec:design_simulation}, with the injection-capacitor charge scale, defined in Section~\ref{sec:operating_configurations}. 
For each discriminator
threshold setting, the injected charge corresponding to 50\% hit efficiency
is extracted and compared with the threshold charge.  The relation is
parameterized as
\[
Q_{\mathrm{thr}} = a Q_{\mathrm{inj}} + b,
\]
where $Q_{\mathrm{inj}}$ is the injection charge and
$Q_{\mathrm{thr}}$ is the threshold-derived charge.

\begin{figure}[htbp]
    \centering
    \includegraphics[width=0.65\textwidth]{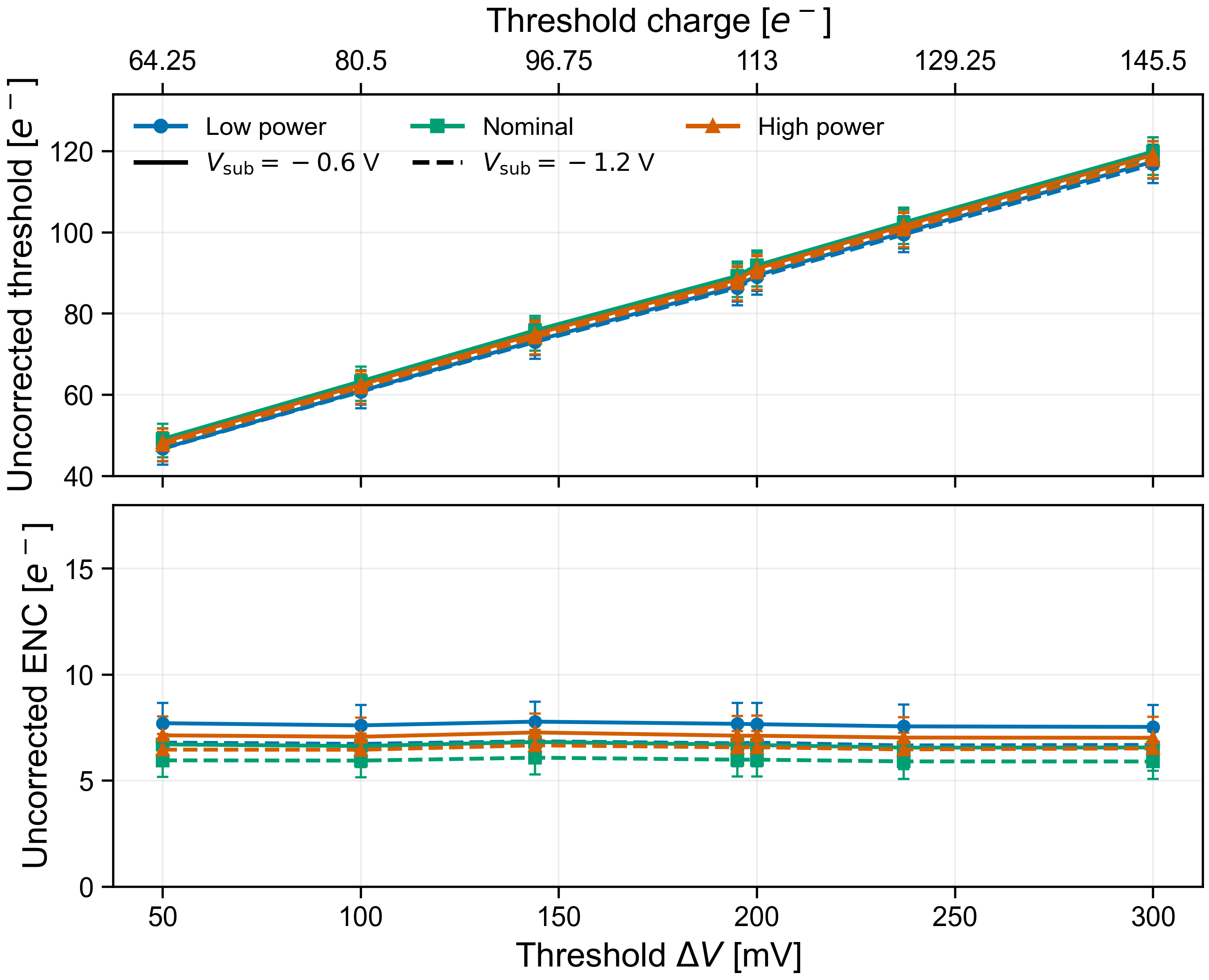}
    \caption{
    Mean threshold (top) and ENC (bottom) as functions of the discriminator
    threshold setting $\Delta V_{\mathrm{Thr}}$ for the three front-end
    power configurations at substrate biases of $-0.6~\mathrm{V}$ and $-1.2~\mathrm{V}$.
    Error bars indicate the pixel-to-pixel spread across the matrix. The vertical axes show the measured S-curve results on the nominal
    injection scale, before applying the charge-scale correction. The upper
    horizontal axis shows the reference threshold charge calculated from
    $\Delta V_{\mathrm{Thr}}$.
    The threshold response is approximately linear over the investigated
    range, while the ENC shows only a weak dependence on threshold setting,
    front-end power, and substrate bias.}
    \label{fig:thr_enc_scan}

\end{figure}

Figure~\ref{fig:thr_enc_scan} illustrates the difference between the
two charge scales. The vertical axes show the threshold and ENC on the
uncorrected injection scale, while the upper horizontal axis shows the threshold charge calculated from $\Delta V_{\mathrm{Thr}}$. The fits give $a=1.156$ and $b=6.22~e^-$ at
$V_{\mathrm{sub}}=-0.6~\mathrm{V}$ and $a=1.172$ and $b=5.85~e^-$ at $V_{\mathrm{sub}}=-1.2~\mathrm{V}$. Per-pixel fits give RMS spreads of
$0.030$ and $0.024$, for $V_{\mathrm{sub}}=-0.6~\mathrm{V}$ and  $V_{\mathrm{sub}}=-1.2~\mathrm{V}$ respectively, corresponding to relative variations of approximately
$2.6\%$ and $2.0\%$. 
Except for Figure~\ref{fig:thr_enc_scan}, the reported threshold, ENC, and timing results are expressed on the global
threshold-derived charge scale. The absolute electron scale is independently
cross-checked with the optical photon-statistics calibration described in
Appendix~\ref{app:absolute_optical_calibration}.

\subsection{Laser effective charge calibration}
\label{sec:laser_charge_calibration}

The NAPA-p2 matrix provides only binary hit information, so the laser-generated charge collected by an individual pixel cannot be measured directly from its output. The collected charge also depends on the beam position relative to the pixel. A pixel-by-pixel effective power-to-charge calibration is therefore required such that the laser timing response can be expressed as a function of signal charge and be compared with internal charge injection results.

The calibration is performed for each pixel using optical threshold scans. For a fixed laser power setting, $P_{\mathrm{laser}}$, the discriminator threshold is scanned and the hit efficiency $\epsilon_{\mathrm{hit}}$ is measured as
\[
\epsilon_{\mathrm{hit}}
(P_{\mathrm{laser}},Q_{\mathrm{thr}})
=
\frac{N_{\mathrm{hits}}}{N_{\mathrm{triggers}}},
\]
where $Q_{\mathrm{thr}}$ is the calibrated threshold charge, $N_{\mathrm{triggers}}$ is the number of laser pulses delivered at each setting, and $N_{\mathrm{hits}}$ is the number of pulses with a recorded pixel hit. The resulting occupancy as a function of threshold forms an optical S-curve. For each laser power setting, the threshold corresponding to 50\% hit efficiency is extracted:
\[
\epsilon_{\mathrm{hit}}
\left(
P_{\mathrm{laser}},
Q_{\mathrm{thr}}^{50\%}
\right)
=
0.5 .
\]
The calibrated threshold charge at this point defines the effective collected charge for that laser power,
\[
Q_{\mathrm{eff}}(P_{\mathrm{laser}})
\simeq
Q_{\mathrm{thr}}^{50\%}.
\]
Repeating this procedure over the laser-power scan gives a pixel-specific calibration curve,
\[
Q_{\mathrm{eff}}
=
Q_{\mathrm{eff}}(P_{\mathrm{laser}}).
\]

\begin{figure}[t]
    \centering
    \includegraphics[width=0.75\linewidth]{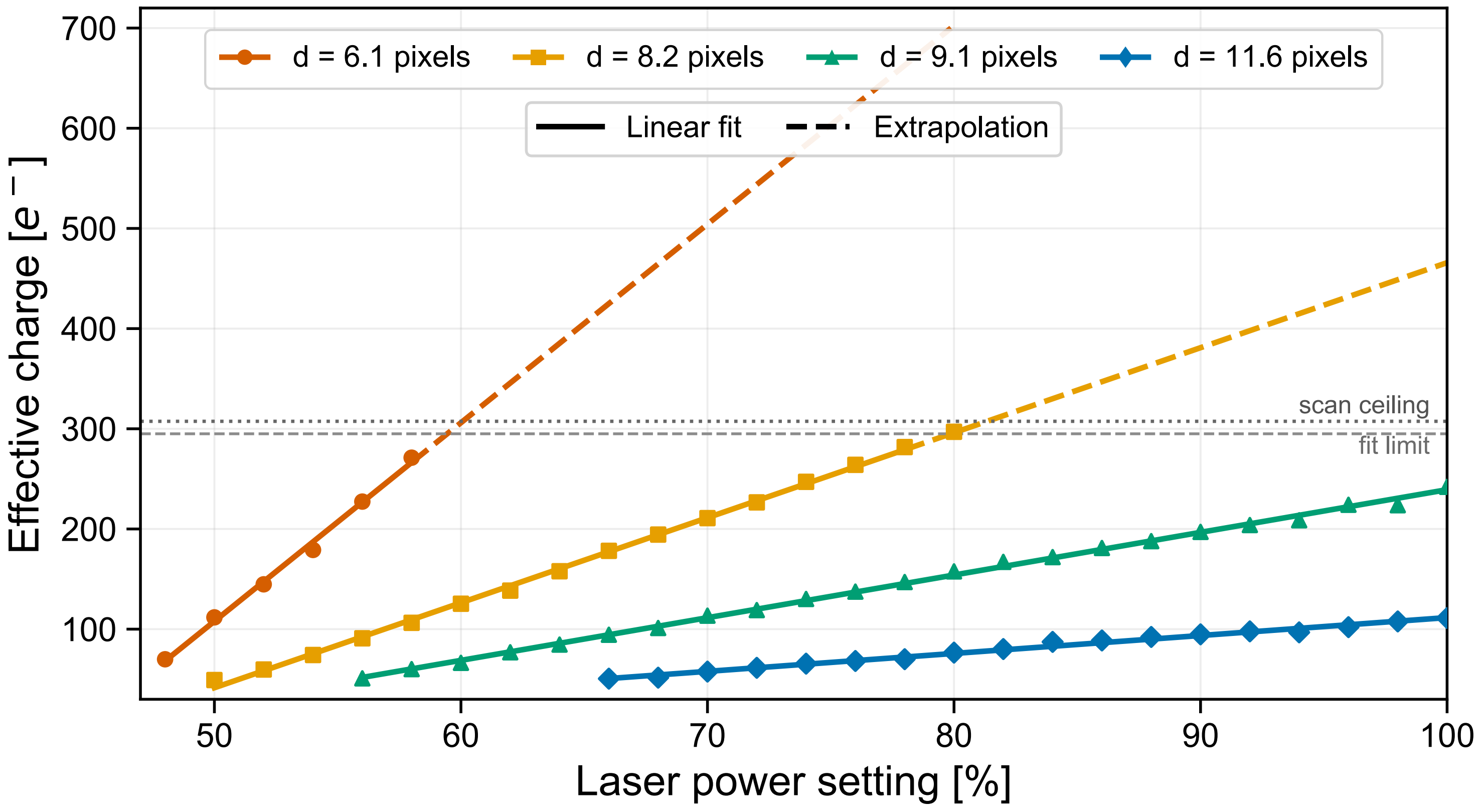}
    \caption{
    Representative pixel-by-pixel laser power-to-charge calibration.
    Filled markers show charge values extracted from the 50\% efficiency
    crossings of optical S-curves. 
    Solid lines show the fitted
    region, while dashed lines show the extrapolation used for higher-charge
    timing points. The colors indicate the distance $d$ from the estimated center of the laser illumination, measured in pixels.
    }
    \label{fig:laser_power_charge}
\end{figure}

Figure~\ref{fig:laser_power_charge} shows the laser power-to-charge
calibration using 40 triggers for representative pixels at different distances from the
center of the laser illumination. The response varies strongly with
position: pixels closer to the illumination center have a steeper increase
of $Q_{\mathrm{eff}}$ with laser power, while pixels farther from the
center have a smaller response. The laser charge scale is therefore
determined pixel-by-pixel in the timing analysis.

The directly measured calibration range is limited by the discriminator
threshold range, corresponding to approximately
$308~e^-$. Above this value, the pixel remains efficient over the full
threshold range and the 50\% efficiency point cannot be measured directly. For the calibration fit, only optical S-curve points with extracted
$Q_{\mathrm{eff}}<295~e^-$ are included in
the linear parameterization
\[
Q_{\mathrm{eff}}(P_{\mathrm{laser}})
=
aP_{\mathrm{laser}}+b ,
\]
leaving a margin below the threshold-scan ceiling.
The fitted relation is then extrapolated to larger effective charges
used in the timing measurements. This extrapolation introduces a systematic
uncertainty on the laser charge axis, but does not affect the measured
delay or jitter at a fixed laser-power setting. This systematic uncertainty
is not included in the pixel-to-pixel intervals reported in
Table~\ref{tab:timing_summary}.

\section{Timing measurement methodology}
\label{sec:timing_observables}
NAPA-p2 does not include an in-matrix TDC or an in-pixel
time-over-threshold measurement. The timing measurements presented here
therefore use external instrumentation to characterize the uncorrected
leading-edge response of the pixel front-end. 
For each event, the measured delay is defined as
\[
\Delta t
=
t_{\mathrm{pix}} - t_{\mathrm{ref}},
\]
where $t_{\mathrm{pix}}$ is the time of the selected pixel output and
$t_{\mathrm{ref}}$ is the timing reference for the applied stimulus. Repeated acquisitions give a distribution of $\Delta t$. At fixed charge, the mean delay $\overline{\Delta t}(Q)$ and timing jitter $\sigma_t(Q)$ are defined as
\[
\overline{\Delta t}(Q)
=
\left\langle \Delta t(Q) \right\rangle,
\qquad
\sigma_t(Q)
=
\sqrt{
\left\langle
\left[
\Delta t(Q)-\overline{\Delta t}(Q)
\right]^2
\right\rangle
}.
\]

\begin{figure}[t]
    \centering
    \includegraphics[width=0.60\linewidth]
    {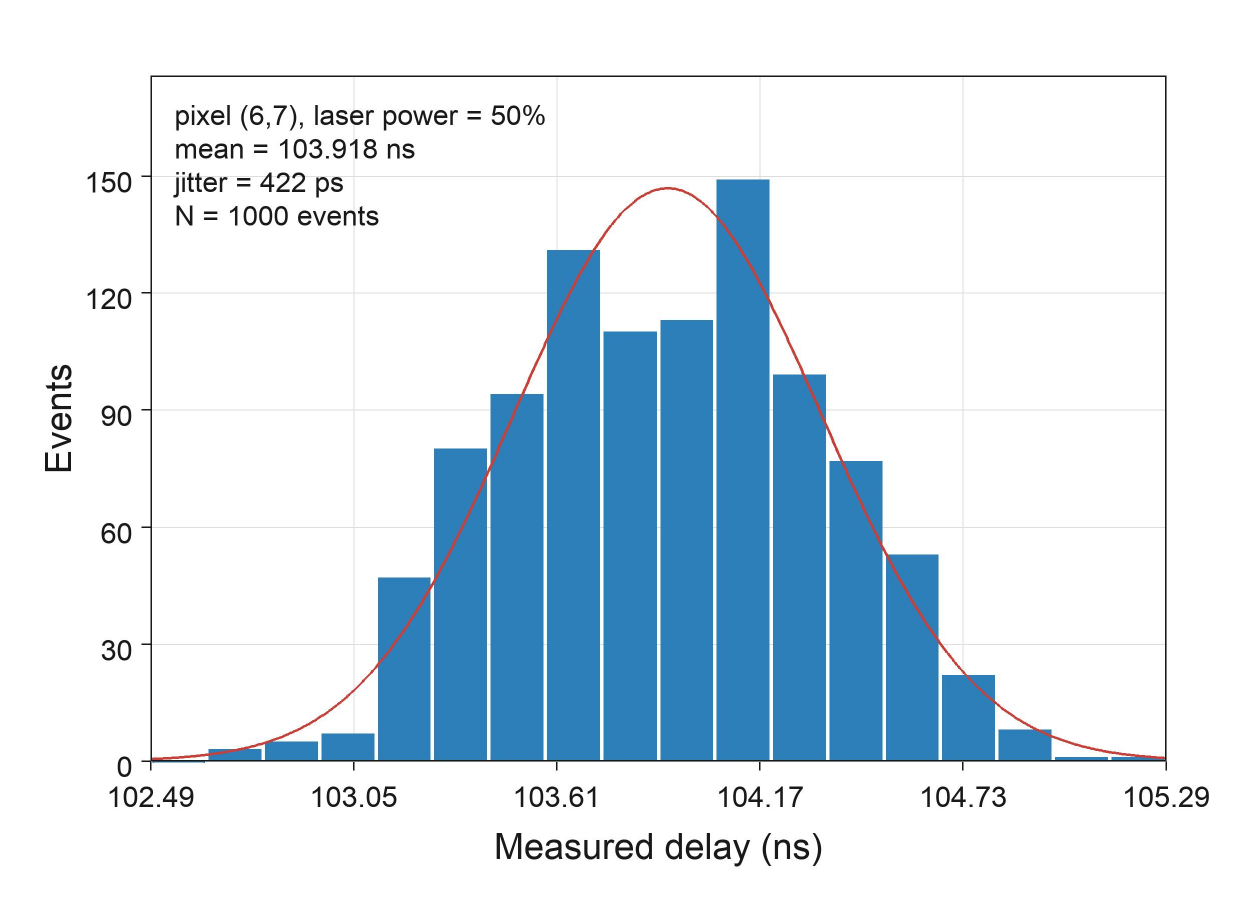}
    \caption{
    Illustrative leading-edge delay distribution for one pixel at a fixed
    laser-power setting, based on 1000 recorded events. The distribution
    has an RMS timing jitter of
    $0.422~\mathrm{ns}$. The Gaussian curve is shown as a visual reference.}
    \label{fig:single_pixel_delay_distribution}
\end{figure}

The charge-dependent time walk $\Delta t_{\mathrm{TW}}$
between two charge points, $Q_1$ and $Q_2$, is defined as
\[
\Delta t_{\mathrm{TW}}(Q_1,Q_2)
=
\overline{\Delta t}(Q_1)-\overline{\Delta t}(Q_2).
\]
This definition reduces sensitivity to fixed timing offsets associated with the timing reference and trigger chain while
preserving the charge-dependent leading-edge response. The reported time walk is evaluated between $Q_1=300~e^-$ and
$Q_2=700~e^-$. For internal injection, $Q$ is the threshold-derived charge. For
laser measurements, $Q$ is the effective collected charge obtained from the
optical S-curve calibration described in
Section~\ref{sec:laser_charge_calibration}. Figure~\ref{fig:single_pixel_delay_distribution} 
shows an example of the distribution of the extracted delay for one pixel at a fixed laser power. The mean of the measured distribution defines the leading-edge delay, while its RMS width defines the timing jitter.  

\subsection{Timing measurement configurations}
\label{sec:measurement_configurations}

The timing measurements use three complementary configurations, summarized in
Table~\ref{tab:timing_measurements}, to characterize
the contributions to the measured timing jitter. The measurements distinguish the instrumental timing floor, the electrical front-end response, and the combined sensor-plus-front-end laser response.
The front-end bypass reference configuration bypasses both the sensor and the analog front-end. It measures the jitter contribution $\sigma_{\mathrm{instr}}$  from the shared timing-reference and readout chain:
\[
\sigma_{\mathrm{bypass,meas}}^2
=
\sigma_{\mathrm{instr}}^2 .
\]

The internal injection configuration applies a calibrated charge to the pixel front-end. It bypasses sensor charge generation and collection, but also includes the jitter contribution $\sigma_{\mathrm{FE}}(Q)$ from the CSA, discriminator, digital output path, and external timing instrumentation:
\[
\sigma_{\mathrm{inj,meas}}^2(Q)
\simeq
\sigma_{\mathrm{instr}}^2
+
\sigma_{\mathrm{FE}}^2(Q).
\]

The laser-injection configuration generates charge optically in the sensor volume. It includes setup and front-end contributions analogous to those in the internal injection configuration, plus additional laser and sensor effects:
\[
\sigma_{\mathrm{laser,meas}}^2(Q_{\mathrm{eff}})
\simeq
\sigma_{\mathrm{inj,meas}}^2(Q_{\mathrm{eff}})
+
\sigma_{\mathrm{optical}}^2(Q_{\mathrm{eff}}).
\]
Here $\sigma_{\mathrm{optical}}$ includes timing fluctuations specific to
the laser measurement, including those from the PicoScope and laser-driver
trigger chain, pulse-to-pulse charge variations, and charge generation
and collection in the sensor.
\begin{table}[htbp]
    \centering
    \caption{Timing measurement configurations and included contributions.}
    \label{tab:timing_measurements}
    \begin{tabular}{lcccc}
        \toprule
        Configuration & Sensor & Front-end & Instrument/readout & Purpose \\
        \midrule
        Front-end bypass & -- & -- & yes & Instrumental reference \\
        Internal injection & -- & yes & yes & Electrical front-end timing \\
        Laser injection & yes & yes & yes & Sensor + laser \\
        \bottomrule
    \end{tabular}
\end{table}

The timing results presented in Section~\ref{sec:timing_results} are obtained
with the internal injection and laser injection configurations. The front-end bypass
measurement is used only to characterize the instrumental timing floor
against which those results are interpreted.

\subsection{Instrumental timing floor}
\label{sec:instrumental_timing_contribution}

The timing spread introduced by the digital readout and external
instrumentation is evaluated using a front-end bypass reference
configuration. In this measurement, no charge is injected into the pixel input. Instead, the pixel output is driven through the digital
path using the reset sequence introduced in Section~\ref{sec:design}. The
\texttt{RST} transition drives the pixel output without sensor charge
collection or analog front-end amplification. This bypasses the sensor and analog front-end while retaining the FPGA timing reference, on-chip digital output routing, signal cables, PicoScope timing measurement, and external digitization.

The RMS spread of the delay distribution in the front-end bypass
configuration gives
\[
\sigma_{\mathrm{instr}}
=
0.24~\mathrm{ns}.
\]
This value is taken as an estimate of the timing floor of the laboratory
measurement chain shared by the internal injection and laser timing measurements. Measured jitter values
approaching $0.24~\mathrm{ns}$ cannot be reliably separated from the
timing resolution of the measurement setup.

\section{Timing performance}
\label{sec:timing_results}
Charge-dependent timing scans are performed using both internal charge injection and laser injection. In both cases, the signal size is varied at fixed discriminator threshold and operating configuration, and repeated acquisitions are used to extract the mean delay and RMS jitter using the definitions in Section~\ref{sec:timing_observables}. Each timing point is measured with 200 captures.

For internal injection, the charge is set by the FastDAC voltage and
converted to the threshold-derived charge using the scale described in
Section~\ref{sec:charge_conv}. For laser excitation, the laser power is
converted to an effective collected charge using the pixel-by-pixel
calibration described in Section~\ref{sec:laser_charge_calibration}. 

\subsection{Internal injection and laser timing comparison}
\label{sec:laser_injection_timing_comparison}

\begin{figure}[t]
    \centering
    \includegraphics[width=0.75\linewidth]{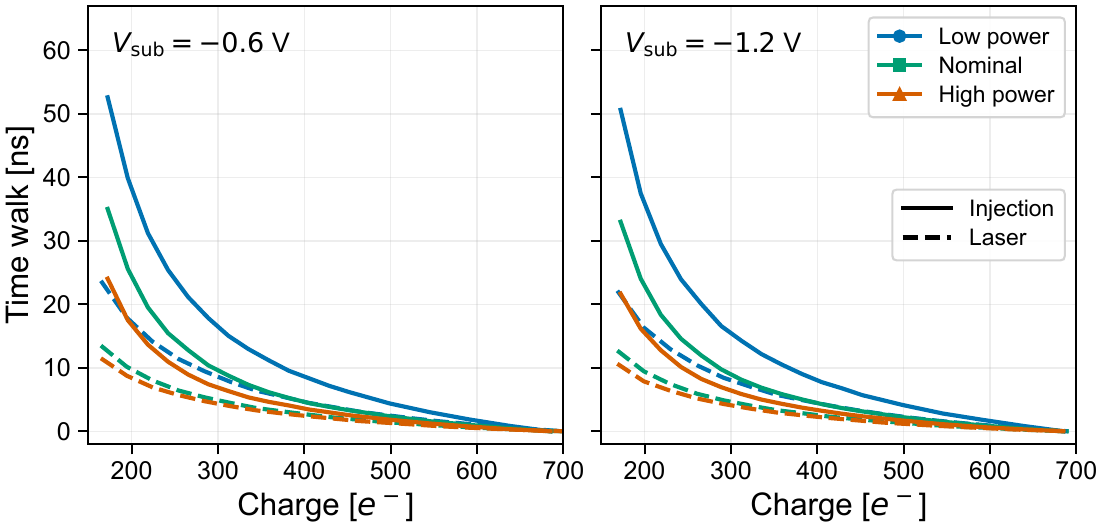}
    \caption{
    Representative pixel time walk measured with internal charge injection
    (solid lines) and laser excitation (dashed lines) for the low-power,
    nominal, and high-power front-end configurations at substrate biases of
    $-0.6~\mathrm{V}$ (left) and $-1.2~\mathrm{V}$ (right). The delay is
    shown relative to the measured delay at $700~e^-$.
    }
    \label{fig:laser_injection_timewalk}
\end{figure}

\begin{figure}[t]
    \centering
    \includegraphics[width=0.75\linewidth]{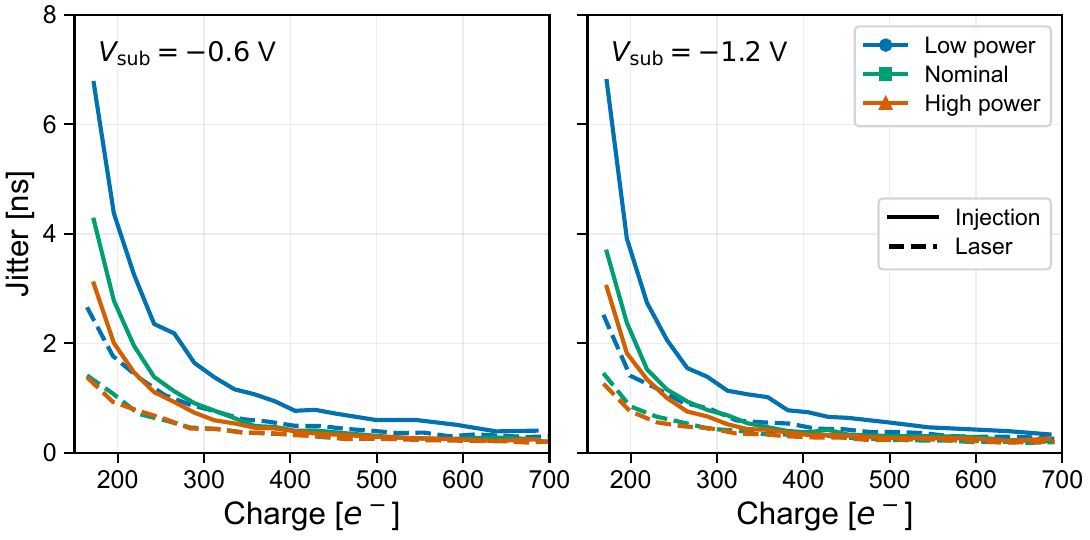}
    \caption{
    Representative pixel timing jitter as a function of signal charge
    measured with internal charge injection (solid lines) and laser
    excitation (dashed lines) for the three front-end power configurations.
    }
    \label{fig:jitter_comparison}
\end{figure}

Internal charge injection provides an electrical reference for the
front-end response, while laser excitation includes charge generation and
collection in the sensor volume. Figures~\ref{fig:laser_injection_timewalk}
and~\ref{fig:jitter_comparison} show the charge-dependent time walk and
jitter for the three front-end power configurations for a representative pixel. Both excitation
methods show the expected leading-edge behavior: smaller signals cross
threshold later and have larger timing jitter. Increasing the front-end
current reduces both time walk and jitter, with the largest improvement
observed between the low-power and nominal configurations.

For a quantitative comparison, Table~\ref{tab:timing_summary} summarizes the time walk between $300$ and $700~e^-$ and the timing jitter at $550~e^-$ for the three power configurations at $V_{\mathrm{sub}}=-0.6~\mathrm{V}$ and
$-1.2~\mathrm{V}$. The jitter is evaluated at $550~e^-$ to reduce any near-threshold effects. The same 22 pixels are used for each result at every operating point. 

Beam tests of a $25~\mu\mathrm{m}$ pitch modified-with-gap APTS sensor fabricated in the
same 65~nm CMOS technology found a seed-pixel most probable signal of approximately
$500~e^-$ for minimum-ionizing particles (MIPs) at
$V_{\mathrm{sub}}=-1.2~\mathrm{V}$, with 99\% detection efficiency
up to a threshold of about $200~e^-$~\cite{AglieriRinella:2024APTS}.
These measurements provide context for the charge range used in these studies.

The reported values are medians over the common pixel sample, with
uncertainties given by the 16th--84th percentile pixel spread, corresponding
to approximately $\pm1\sigma$ for a Gaussian distribution. These intervals do not include
the systematic uncertainty associated with extrapolating the laser charge
calibration beyond its directly measured range.

\begin{table}[htbp]
\centering
\caption{
Timing performance measured with internal injection and laser excitation
using a common set of 22 pixels. Time walk is evaluated
between 300 and $700~e^-$, and jitter is evaluated at $550~e^-$. Central
values are medians, and uncertainties span the 16th--84th percentiles
across pixels.
}

\label{tab:timing_summary}
\begin{tabular}{llcccc}
\toprule
$V_{\mathrm{sub}}$
& Configuration
& \multicolumn{2}{c}{Time walk [ns]}
& \multicolumn{2}{c}{Jitter at $550~e^-$ [ns]} \\
\cmidrule(lr){3-4}
\cmidrule(lr){5-6}
& & Injection & Laser & Injection & Laser \\
\midrule
$-0.6$ V & Low power
& $16.7^{+0.8}_{-0.5}$ & $12.2^{+2.3}_{-2.3}$
& $0.56^{+0.03}_{-0.02}$ & $0.44^{+0.09}_{-0.06}$ \\
$-0.6$ V & Nominal
& $9.9^{+0.4}_{-0.6}$ & $7.3^{+1.5}_{-1.5}$
& $0.30^{+0.02}_{-0.02}$ & $0.30^{+0.05}_{-0.05}$ \\
$-0.6$ V & High power
& $7.1^{+0.2}_{-0.3}$ & $6.0^{+0.8}_{-1.0}$
& $0.28^{+0.02}_{-0.01}$ & $0.27^{+0.05}_{-0.03}$ \\
\midrule
$-1.2$ V & Low power
& $15.7^{+0.8}_{-0.4}$ & $11.5^{+2.3}_{-2.0}$
& $0.48^{+0.02}_{-0.02}$ & $0.41^{+0.10}_{-0.06}$ \\
$-1.2$ V & Nominal
& $9.2^{+0.4}_{-0.5}$ & $6.9^{+1.5}_{-1.2}$
& $0.28^{+0.02}_{-0.02}$ & $0.26^{+0.07}_{-0.03}$ \\
$-1.2$ V & High power
& $6.7^{+0.2}_{-0.3}$ & $5.6^{+0.8}_{-0.8}$
& $0.27^{+0.03}_{-0.01}$ & $0.25^{+0.05}_{-0.03}$ \\
\bottomrule
\end{tabular}
\end{table}

The laser and internal injection measurements show the same qualitative dependence on
signal charge and front-end power. The laser time-walk
medians are systematically lower, while the jitter values are comparable
and approach the instrumental timing floor of $\sigma_{\mathrm{instr}}=0.24~\mathrm{ns}$ at nominal and high power.
Differences between the
two measurements may arise from the extrapolated laser charge calibration
and their different timing-reference paths and are therefore not
interpreted as a sensor-related timing contribution.

\subsection{Power--timing trade-off}
\label{sec:power_timing_tradeoff}

The timing scans in Figs.~\ref{fig:laser_injection_timewalk}
and~\ref{fig:jitter_comparison}, together with the summary values in
Table~\ref{tab:timing_summary}, show a clear improvement with front-end
current. Moving from the low to the nominal power configuration
substantially reduces both time walk and jitter, consistent with an
increased signal slew rate at the discriminator input. 

At nominal and high power, the measured jitter approaches the instrumental
timing floor of $\sigma_{\mathrm{instr}}=0.24~\mathrm{ns}$, limiting the
sensitivity of the present setup to further improvements in the intrinsic
front-end response. The benefit of increased front-end current is therefore most clearly resolved at lower charge, where the measured jitter is sufficiently larger than the instrumental contribution.

The timing variation between $V_{\mathrm{sub}}=-0.6~\mathrm{V}$ and
$-1.2~\mathrm{V}$ is smaller than that observed between the front-end
power configurations. Front-end current is therefore the dominant
controllable parameter among the operating conditions studied. The low-power configuration corresponds to
approximately $0.2~\mu\mathrm{W}$ per pixel, or
$32~\mathrm{mW/cm^2}$, providing a useful
reference point for future large-area, air-cooled detector concepts.

\section{Conclusion}

NAPA-p2 was designed to investigate whether a compact MAPS front end can provide low noise and sub-nanosecond jitter while exploring the power constraints relevant to large-area detectors. The prototype has been characterized using calibrated internal
charge injection and pulsed 1080~nm laser excitation. 

The measured threshold and noise agree with the post-layout design simulations and demonstrate uniform threshold response across the
$24\times24$ pixel matrix. At $V_{\mathrm{sub}}=-0.6~\mathrm{V}$, the mean threshold is $112.5\pm3.6~e^-$, compared with the simulated value of $113~e^-$. The corresponding mean ENC is $7.7\pm1.2~e^-$,  consistent with the
simulated value of $7~e^-$. Fake-hit rate measurements show that more than
98\% of the matrix remains quiet over the studied operating range.

Laser excitation exhibits the same dependence on signal charge and front-end power as internal injection scans, with comparable jitter values. The timing measurements demonstrate a clear power--timing trade-off. At
$V_{\mathrm{sub}}=-0.6~\mathrm{V}$ and an input charge of $550~e^-$, the
median jitter with internal injection decreases from $560~\mathrm{ps}$ in the
low-power configuration to $300~\mathrm{ps}$ at nominal power and
$280~\mathrm{ps}$ at high power. The nominal post-layout simulation
predicts an intrinsic front-end jitter of approximately $220~\mathrm{ps}$,
excluding the digital readout and external instrumentation. The front-end-bypass measurement gives an instrumental timing floor
of $0.24~\mathrm{ns}$. At nominal and high power, the measured jitter
approaches this value, limiting sensitivity to further improvements in the timing performance.

These results provide the first characterization of the NAPA-p2 threshold, noise, and power--timing performance, establishing a baseline for future design iterations. Both internal injection and laser excitation demonstrate sub-nanosecond jitter, which does not capture all contributions to the timing resolution of a complete detector. Three power configurations are probed. Only the
low-power setting has an estimated analog pixel power density within the expected air-cooling range, at $32~\mathrm{mW/cm^2}$. Beam tests will extend this characterization to minimum-ionizing particles
and assess the timing response under detector conditions. Future prototypes will work towards incorporating a TDC and time-over-threshold capabilities for timing and charge estimation while studying their impact on pixel area and power consumption. 
\appendix

\section{Absolute charge calibration}
\label{app:absolute_optical_calibration}

An independent optical calibration based on photon statistics is used as a
cross-check of the threshold-to-charge conversion used in the main
analysis. The method follows a photon-transfer approach: the mean
collected signal and its variance are measured from optical S-curves, and
their relation is used to extract the conversion between threshold-DAC
units and electrons.

For a stable pulsed optical source, the number of collected photoelectrons $N_e$ fluctuates according to Poisson statistics,
\[
N_e \sim \mathrm{Poisson}(\lambda),
\qquad
\mathrm{Var}(N_e)=\lambda ,
\]
where $\lambda$ is the mean number of collected electrons. For a fixed optical intensity and integration window, the discriminator threshold is scanned to obtain an optical S-curve. The 50\% efficiency point gives the mean signal position, $M$, in threshold-DAC units. The S-curve width gives the total fluctuation, $\sigma_{\mathrm{tot}}$, in the same units.

The measured width contains both the front-end noise and the photon-statistics contribution:
\[
\sigma_{\mathrm{tot}}^2
=
\sigma_0^2
+
\sigma_{\mathrm{ph}}^2 ,
\]
where $\sigma_0$ is the front-end noise measured from internal injection or no-light scans. If the conversion from threshold-DAC units to electrons G is
\[
G
=
\frac{e^-}{\mathrm{DAC}},
\]
then the mean collected charge is
\[
\lambda
=
G M .
\]
The photon-statistics variance expressed in threshold-DAC units is therefore
\[
\sigma_{\mathrm{ph}}^2
=
\frac{\lambda}{G^2}
=
\frac{M}{G}.
\]
Thus,
\[
\sigma_{\mathrm{tot}}^2 - \sigma_0^2
=
\frac{M}{G},
\]
or equivalently,
\[
G
=
\frac{M}{\sigma_{\mathrm{tot}}^2-\sigma_0^2}.
\]

By measuring optical S-curves at several intensities and plotting
\[
\sigma_{\mathrm{tot}}^2-\sigma_0^2
\quad \mathrm{versus} \quad
M,
\]
the slope gives $1/G$, allowing the electron-per-DAC conversion to be
extracted without relying directly on the nominal injection capacitance.

The calibration uses a population of 95 directly illuminated pixels
measured at 11 integration windows. Applying this method gives a
population-level calibration of
\[
G = 0.0150 \pm 0.0007~e^-/\mathrm{threshold\text{-}DAC~code}.
\]
Using the threshold-DAC conversion of $45.78~\mu\mathrm{V}$ per \text{DAC~code}, this
corresponds to
\[
Q = (328 \pm 15)\,\Delta V_{\mathrm{Thr}},
\]
where $Q$ is in electrons and $\Delta V_{\mathrm{Thr}}$ is in volts. This
is consistent with the design conversion of approximately
$325~e^-/\mathrm{V}$.

The photon-transfer result provides an independent cross-check of the
threshold-derived charge scale used for the timing and laser-calibration
results in the main analysis, with agreement within the quoted uncertainty.

\acknowledgments
The development of NAPA was supported by the Department of Energy’s Laboratory Directed Research and Development program at SLAC National Accelerator Laboratory under Contract No. DE-AC02-76SF00515 (MPO No.~473365). We would like to acknowledge the excellent cooperation of CERN WP1.2 and the ALICE Collaboration. NAPA uses the pixel mask developed and optimized by CERN WP1.2, which also offered the opportunity to fabricate the prototype in a shared engineering run. This greatly facilitated prototyping, as no multi-project wafer (MPW) runs were available for this technology at the time.

M.~Vassilev was supported by the High Energy Physics Consortium for
Advanced Training (HEPCAT) fellowship for her work on NAPA and
training in particle-detector instrumentation. HEPCAT is funded by the
U.S. Department of Energy, Office of Science, Office of High Energy
Physics, under Award No.~DE-SC0022313.

The authors used ChatGPT (OpenAI) to assist with manuscript revision and
the development of scripts for data analysis and figure preparation.
The authors verified the results and figures against the underlying data and take responsibility for the final manuscript.

\bibliographystyle{JHEP}
\bibliography{references}

\end{document}